# Spatial filtering for two-photon excited fluorescence microscopy by using a wave-guiding grating

**Lina Grineviciute[a], Chi-Hau Chen[b], Julianija Nikitina[a], Yun-Xin Huang[b], Kestutis Staliunas[a,c,d], Shih-Hui Gilbert Chang[e], Jui-Chi Chang[b], and Chia-Yuan Chang[b,*]**

[a] *Department of Laser Technologies, Center for Physical Sciences and Technology (FTMC), Vilnius LT-02300, Lithuania*
[b] *Department of Mechanical Engineering, National Cheng Kung University, Tainan 70101, Taiwan*
[c] *Catalan Institution for Research and Advanced Studies (ICREA), Barcelona 08010, Spain*
[d] *Universitat Politècnica de Catalunya (UPC), Department de Física, Terrassa (Barcelona) 08222, Spain*
[e] *Department of Photonics, National Cheng Kung University, Tainan, 70101, Taiwan*
**cychang0829@gs.ncku.edu.tw*

**Abstract:** The ultrafast laser provides femtosecond-level laser pulses with high peak power. A strong electric field can be generated by highly spatially focused light, producing nonlinear optical phenomena. One important application is multiphoton excited fluorescence microscopy (MPEFM), which provides axially resolved and sub-micron-resolution fluorescence imaging. MPEFM has been widely adopted for noninvasive inspection, biomedical diagnosis, and quantitative 3D morphometry. However, in a real optical system, stray light from scattering and ambient light leakage would cause significant background noise, reduce image contrast, and even produce ghost images. A wave-guiding grating (WGG) with a curved nanostructure on a substructure with Fano-like resonances is introduced, providing efficient spatial filtering for ultrafast lasers and effectively eliminating stray light. The optical dispersion of WGG was successfully analyzed to estimate the effect on ultrashort laser pulses. In experiments, the MPEFM integrated with WGG is proposed and the image of a biological specimen can show a significant improvement in contrast. The background noise induced by stray light is reduced 12% and the ghost image is successfully eliminated by 63%.

## 1. Introduction

With the development of advanced ultrafast laser technology, laser energy can be concentrated into femtosecond laser pulses via mode-locking techniques, producing high peak laser power. After spatial focusing with a high numerical aperture (NA) objective, the energy density can be further increased to enable nonlinear optical phenomena in the specimen, including multiphoton excitation, harmonic generation, and self-phase modulation [1]. Multiphoton excited fluorescence microscopy (MPEFM) is widely used for high-resolution and axial-resolved fluorescence imaging. Unlike confocal microscopy, the near-infrared (NIR) wavelength for multiphoton excitation greatly reduces scattering and out-of-focus phototoxicity, enabling deep-tissue imaging applications [2,3]. MPEFM has been applied to the volumetric reconstruction of structures in various tissues, including skin, vessels, organ biopsies, and embryos [4-8]. In neurobiology, MPEFM can show long-term imaging of neural morphology and circuit activity in living mice and zebrafish [9-11]. Label-free collagen distribution can be imaged using second-harmonic generation (SHG) for cancer and skin disease prediction [12]. Third-harmonic generation (THG) is sensitive to refractive index differences and is used to accurately determine organelle boundaries, such as lipid droplets in tissues [13,14]. Furthermore, defects and structures in substrates can be inspected noninvasively in 3D by multiphoton photoluminescence [15,16]. Based on the multiphoton excitation mechanism, various innovative microscopy techniques have been developed for higher contrast, higher quantitative accuracy, and faster imaging, including fluorescence lifetime imaging, temporal focusing microscopy, multiphoton light-sheet microscopy, and deep learning-assisted analysis, thereby extending their potential applications in research, industry, and clinical diagnosis [17,18].

However, several practical issues would degrade MPEFM performance, including optical dispersion, aberrations, and stray light. Optical dispersion occurs when the refractive index of the medium is wavelength-dependent, causing spectral components to propagate at different phase velocities. The ultrashort laser pulse would broaden or distort, since spectral components are not well interfered in phase to produce transform-limited pulses. The laser pulses with reduced peak power lower the multiphoton excitation efficiency and the MPEFM image intensity. In the MPEFM system, the optical dispersion is usually pre-compensated by using chirped mirrors, a prism compressor, or a grating-based compressor [1,19-21]. Spatial light modulators (SLM) and deformable mirrors (DM) could be integrated to provide higher-order dispersion compensation [22,23]. The aberrations arise from imperfections in the optical components, system misalignment, environmental disturbances, or sample-induced refractive-index inhomogeneity. The laser focus would degrade from a diffraction-limited focus, distorting the spatial energy distribution. Adaptive optics (AO) can measure wavefront variations and compensate for aberrations to restore image quality. For wavefront correctors, DM has high efficiency and a fast response for real-time compensation. SLM has a high pixel density and no channel coupling, making it suitable for complex wavefront modulation and high-order aberration compensation [24,25]. The stray light might come from the ambient light leakage, scattering, and reflection from the optical components. It usually reduces image contrast, increases background, and causes ghost images [26-28]. Although post-imaging processing could help correct image shading and background issues [29], it does not fundamentally solve the problem. To address this issue, an iris diaphragm can be used to restrict the light passing through the optical system, thereby eliminating stray light. But the signal light will also be reduced [30]. A classical spatial filter, consisting of an objective and a pinhole, can remove high-spatial-frequency noise, producing a clean Gaussian beam profile. However, the pinhole would be easily damaged by the high peak power of the ultrashort pulses if it were not carefully aligned, even with a reflective metal coating [31]. Other techniques, such as a special illumination scheme and time-gated detection, are proposed to eliminate stray light [32,33]. However, they require a complicated optical setup and synchronization.

Photonic crystals (PhCs) are structures in which the refractive index is periodically modulated on a scale of optical wavelengths [34]. The periodic media can be designed to create photonic bandgaps (PBGs) and therefore to manipulate light propagation according to different wavelengths and polarization states [35]. PhCs can be used to realize specific optical components, including logic gates, power splitters, polarization splitters, compact single-mode lasers, and a variety of sensors [36-38]. Furthermore, PhCs can exhibit exceptional properties, including negative refraction, self-collimation, and spatial filtering, which are hard to achieve with common optical components [39]. Among the various photonic crystal based devices, wave-guiding gratings (WGG) consist of a nanostructured thin film fabricated on a nano-modulated substrate. The Fano-like resonances in WGG are sensitive to laser wavelength and incidence angle [40]. Therefore, the WGG can be used for spatial filtering and has been applied in a laser cavity to suppress the higher-order laser modes, improving beam quality [41]. The WGG offers simple, compact integration for ultrafast laser applications, such as MPEFM, pump-probe measurements, and ultrafast spectroscopy, providing significant background noise reduction.

In this study, a WGG is inserted into the MPEFM to eliminate stray light and improve MPEFM image quality. Compared with a classical spatial filter with a pinhole, the WGG is easier to align and has much greater power tolerance. Furthermore, the dispersion of WGG is estimated using spatial-spectral interferometry (SSI) to assess its influence on ultrashort laser pulses. The WGG exhibits low dispersions, making it a preferable component for spatial filtering in MPEFM. Lastly, the MPEFM images of the biotissue specimen show a significant improvement in contrast after stray light is eliminated. The SLM-generated high diffraction order beam, which causes ghost images in MPEFM, can be greatly reduced by WGG in experiments.

## 2. System and method

### *2.1. System setup*

The schematic diagram of two-photon excited fluorescence microscopy (TPEFM) integrated with WGG is shown in Fig. 1. The light source is a Ti:Sapphire ultrafast pulse laser (Chameleon Ultra II, Coherent) with a power of around 440 mW at a wavelength of 1030 nm and the repetition rate is 80 MHz. A half-wave plate (HWP) and a polarizing beam splitter ($PBS_1$) were used to adjust the power while maintaining the polarization. Next, the following setup had two different compensation paths. The first path was the optical aberration compensator. The laser beam was expanded to 6.9 mm after a beam expander (ZBE1B, Thorlabs) to fill the aperture size of SLM (PLUTO-2.1-NIR-149, HOLOEYE) for phase modulation. The SLM provided the combination of Zernike modes to correct the aberration and an additional grating phase was added to separate the modulated beam from the 0-order beam. The following lenses, $L_1$ and $L_2$ ($f_1$ = 200 mm and $f_2$ = 100 mm), reduced the beam size and relayed the SLM plane onto WGG. Another compensation path is an ultrashort pulse compressor. A blazed grating (600 line/mm; GR25-0610, Thorlabs) separated the spectral components of the incident beam into different angles. On the grating's Fourier plane transformed by lens $L_3$ ($f_3$ = 100 mm), different wavelengths were spatially decoupled by focusing on distinct positions according to the grating equation. Therefore, the diffracted beam was transformed into a line shape and a liquid lens (EL-12-30-TC-VIS-16D, Optotune) applied a quadratic phase, inducing the negative group delay dispersion (GDD) for compensation. The detailed design will be introduced in Section 2.3. The following relay lenses, $L_4$ and $L_5$ ($f_4$ = 100 mm and $f_5$ = 150 mm), were used to image the GDD-modulated beam onto mirror $M_1$. Then, the beam was reflected back through the path and separated by the beam splitter ($BS_1$).

After passing through either the optical aberration compensator or the ultrashort pulse compressor, the laser beam was incident on either the WGG or the reference mirror $M_2$, depending on the beam block position. Note that the beam was incident on WGG at 1° to have spatial filtering at maximum power efficiency. The following relay lenses, $L_6$ to $L_9$ ($f_6$ = 75 mm, $f_7$ = 125 mm, $f_8$ = 300 mm, and $f_9$ = 400 mm), were used to guide the laser beam into the TPEFM. With a pair of galvanometers (6215H+6757, Cambridge Technology) as a 2D scanner and a piezo objective scanner (PD72Z4CAQ, Physik Instrumente), 3D scanning of the specimen was achieved at sub-μm resolution. Large-scale scanning was performed by integrating with a three-axis stepper motor stage (H117E1N4, Prior Scientific). In this study, a 20x objective lens (NA=0.8; UPLXAPO20X, Olympus) focused the laser, and the fluorescence signal was passed through the dichroic mirror (FF670-SDi01-25x36, Semrock) and a short-pass emission filter (FF01-680/SP-25, Semrock), eliminating the excitation light. Finally, a photomultiplier tube (PMT; H10721-210+C6438-02, Hamamatsu Photonics) was used to detect the fluorescence and the weak photon current was amplified to voltage signals. Then, a self-built discriminator filtered the background noise and converted the voltage signal to digital pulse sequences. An FPGA (PXI-7842, National Instruments) with a high-speed counter accumulated the digital pulses, revealing the fluorescence intensity. Finally, the fluorescence images were reconstructed by collecting fluorescence intensity data for each pixel, obtained by synchronizing the scanner with the FPGA.

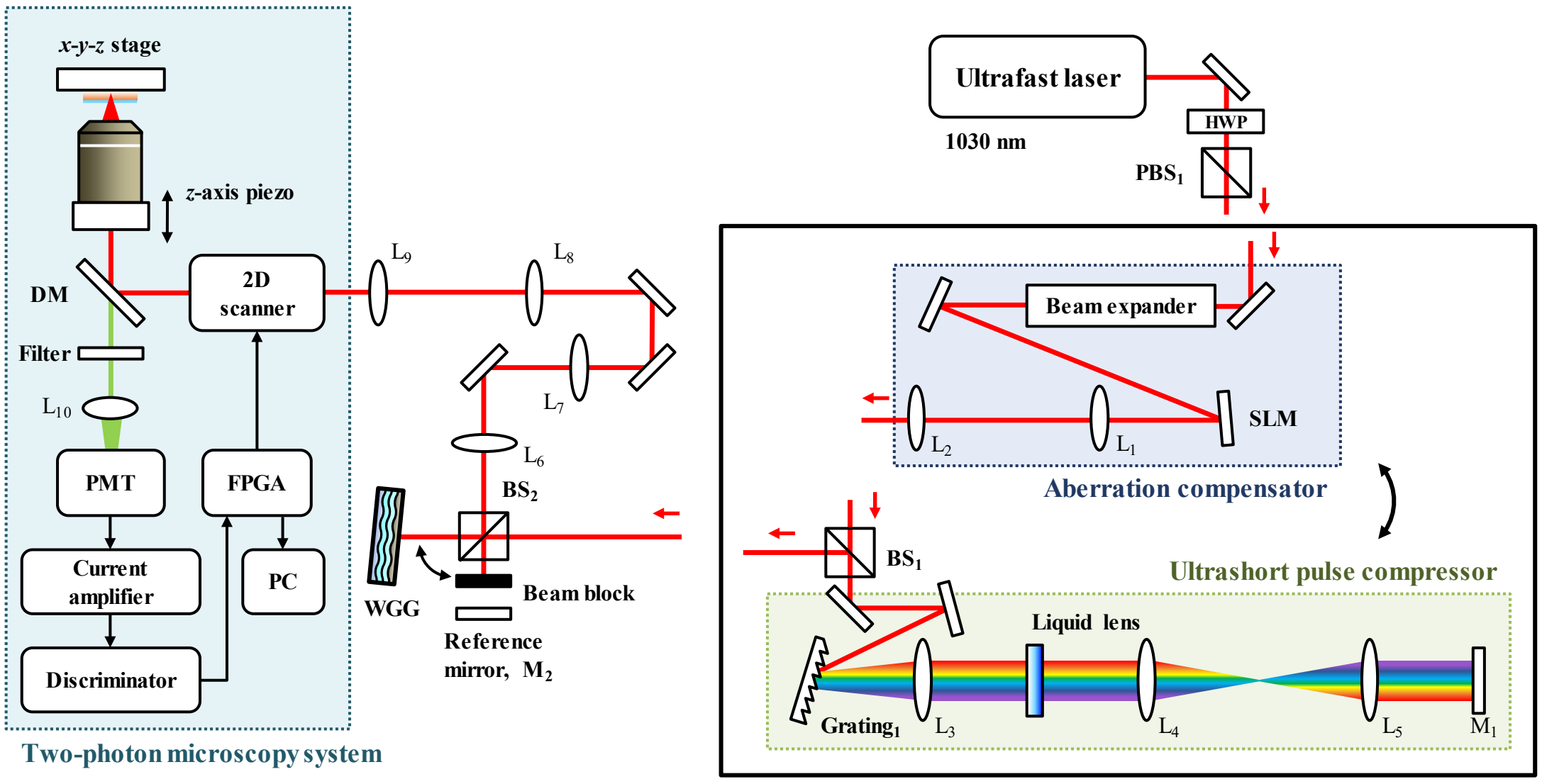

Fig. 1 Schematic for system setup of TPEFM integrated with SLM-based aberration compensator and ultrashort pulse compressor.

## *2.2. Surface grating design*

The WGG structure was fabricated on a fused silica substrate ($n_{sub} = 1.45$ for 1030 nm wavelength) patterned with surface-relief gratings that defined the corrugation of the deposited layer. The grating period was 625 nm, with a modulation depth of approximately 220 nm. A single-layer thin film of hafnium dioxide ($HfO_2$, $n_H = 2.01$ for 1030 nm wavelength), a high-refractive-index dielectric material that supports the excitation of Fano resonances, was deposited onto the grating structure using ion-beam sputtering with optimized process parameters. The Fig. 2 (a) is the photograph of the fabricated WGG structure, showing the effective surface area on the sample 13 × 15 mm, and the cross-section of the functional periodic structure is shown in the SEM image in Fig. 2 (b) where the high refractive index single-layer conformally replicates the morphology of the structured substrate. The thickness of the coating was optimized to achieve the angular filtering in reflectance for 1030 nm wavelength at zero-angle of incidence for *P* polarization (polarization perpendicular to the WGG structural lines). Fig. 2 (c, d) provide the comparison of simulated and spectrophotometrically measured optical characteristics of the WGG structure. Experimental data follows theoretical predictions with a 4 nm spectral shift of the resonance to the longer wavelengths spectral range.

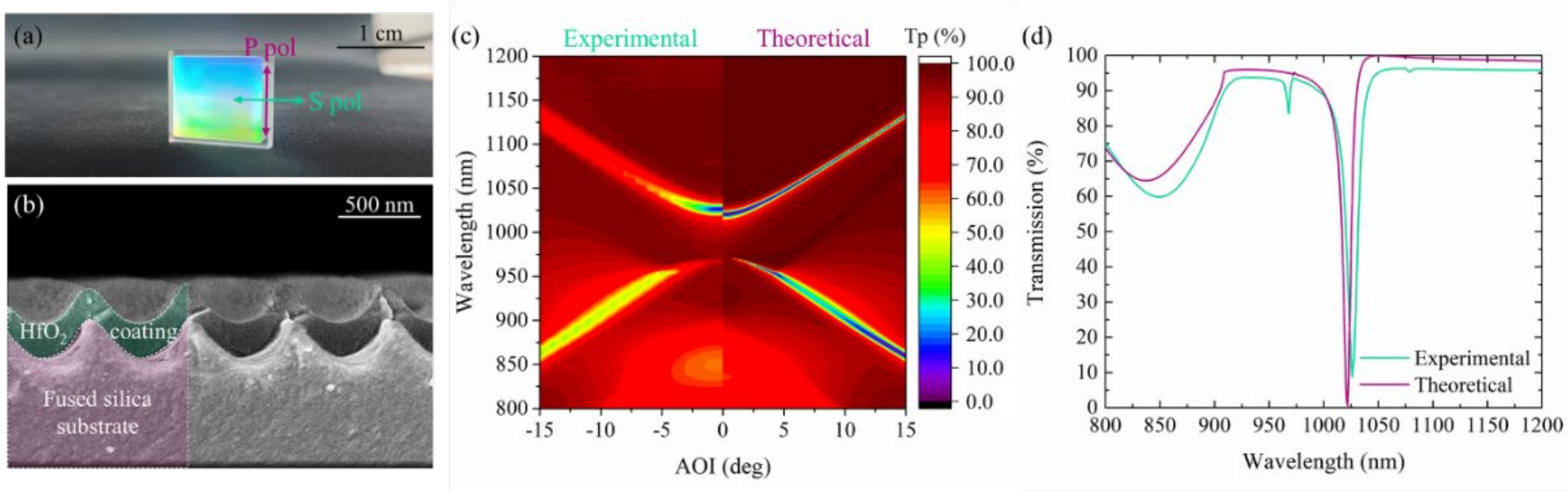

Fig. 2 (a) Photograph of the fabricated WGG with indicated polarizations directions and (b) corresponding SEM image of the structure cross-section. (c) Comparison of the zero-order transmittance maps as a function of wavelength and angle of incidence (AOI) obtained from the simulations and experiments with (d) the corresponding transmission spectra cross-sections at zero-angle of incidence.

## *2.3. Liquid lens-based ultrashort pulse compressor*

In order to compensate for the optical dispersion of the optical system and WGG, a liquid lens-based ultrashort pulse compressor shown in Fig. 1 was proposed to provide negative GDD. Fig. 3(a) shows the schematic of the pulse compressor. The $grating_1$ spatially expanded the spectrum of the laser with the incident angle $\theta_i$ of 24°. The laser central wavelength was 1030 nm and had bandwidth of 12 nm. The resulting first diffraction angle $\theta_d$ was 12.20° and expanded angle $\theta_m$ was 0.42°. The lens $L_3$ collimated and transformed the beam to a line shape with a width $w$ of 1.48 mm onto the liquid lens, where was the grating’s Fourier plane. The quadratic phase $P$ provided by the liquid lens can be described as

$$P = \frac{1}{2f_L}x^2 = ax^2, \tag{1}$$

where $x$ is the lateral position relative to the lens center and $f_L$ is the focal length of the liquid lens.

Fig. 3(b) shows the simulation of the quadratic phase provided by the liquid lens at focal lengths of −200, −100, 0, 100, and 200 mm, as indicated by the red, yellow, green, cyan, and blue curves, respectively. The region enclosed by the magenta dotted line indicated the width $w$ where the laser spectrum was expanded, and the lateral position $x$ mapped to the spectral component with a different laser angular frequency $\omega$. The spatial quadratic phase induced by the liquid lens provided the quadratic spectral phase, which was GDD, and can be expressed as

$$kax^2 = \frac{1}{2}GDD(\omega - \omega_0)^2, \qquad k = \frac{2\pi}{\lambda_0}, \tag{2}$$

where $k$ is the wave number, $\omega_0$ is the central angular frequency, and $\lambda_0$ is the central wavelength. Therefore, changing the liquid lens control current varied the quadratic phase that provided GDD. In the experiment, an SSI setup measured the laser spectral phase and estimated the GDD. Fig. 3(c) shows the change in GDD for different liquid-lens control currents, ranging from −20 to 20 mA, relative to 0 mA. The GDD exhibited an approximately linear dependence on the liquid-lens control current with a fitted slope of 641.4 $fs^2$/mA, as shown by the red dotted line in Fig. 3(c). In the current setup, the GDD modulation could vary from $-1.2×10^4$ to $1.5×10^4$ $fs^2$, which was sufficient to compensate for the dispersion of the optical system and WGG.

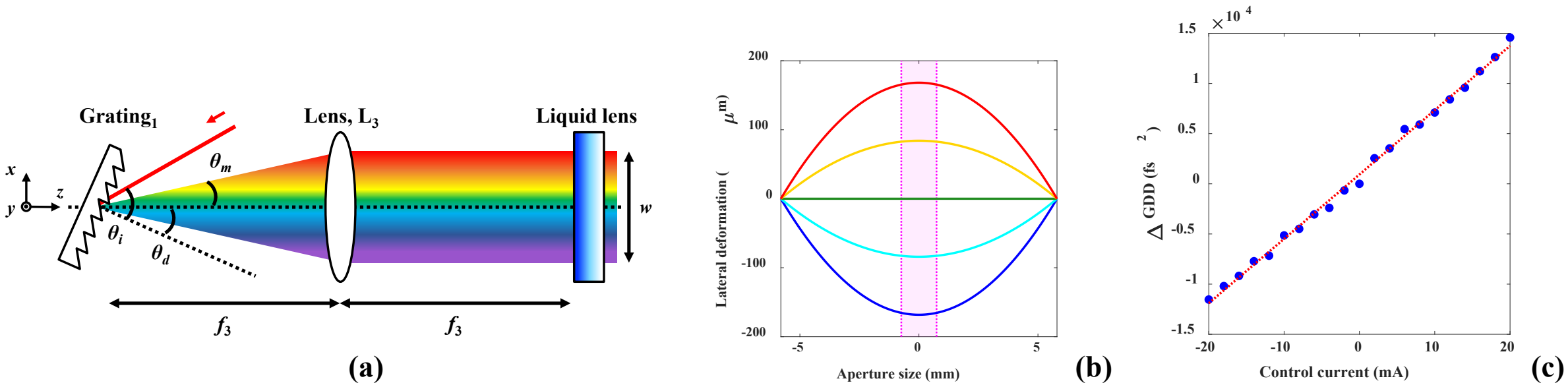

Fig. 3 (a) Schematic of liquid lens-based ultrashort pulse compressor. (b) Simulation of liquid lens profile deformation at focal lengths of −200, −100, 0, 100, and 200 mm, indicated by red, yellow, green, cyan, and blue curves. The region enclosed by magenta dotted lines indicates the laser spectrum. (c) Experimentally measured relationship between the liquid lens control current and GDD. The blue circles are experimental data, and the red dotted line is the fitted line.

## 3. Experimental results

### *3.1. Angular filtering performance and WGG-induced dispersion*

To evaluate the angular filtering performance, the WGG in Fig. 1 was tilted horizontally to have different incident angles, and the corresponding reflection efficiency was measured at the central wavelength of 1030 nm, as shown in Fig. 4(a). The maximum reflection efficiency occurred at an incident angle of approximately 1° and the efficiency decreased rapidly at larger incident angles. The angular filtering bandwidth, in FWHM (full width at half maximum), was estimated to be around 4°, enabling suppression of high-spatial-frequency noise. However, the WGG-induced optical dispersion should be estimated to evaluate its effect on the ultrashort laser pulse.

An SSI setup was integrated to reconstruct the spectral phase of the laser for dispersion estimation, as shown in Fig. 4(b). The HWP rotated the laser polarization to adjust the power ratio between the reflected and transmitted beams after $PBS_1$, with the reflected beam serving as the reference and the transmitted beam as the signal. The reference beam is *s*-wave and the mirror $M_4$ was used to adjust the optical delay for interference contrast. After the beam passed through the quarter-wave plate (QWP) twice, the polarization was rotated to the *p*-wave and transmitted through $PBS_2$. The signal beam first passed through the ultrashort pulse compressor for spectral phase modulation and was then reflected by $BS_1$ to WGG. The WGG was slightly downward to separate the reflected beam from the input. Next, the signal beam and reference beam were combined at $BS_2$ with a crossing angle and interfered on the camera (UI-3370CP Rev. 2, iDS). The spectral components were separated in the $x$-direction by the Grating$_2$ (600 line/mm; GR25-0610, Thorlabs) and a cylindrical lens $L_{x11}$ ($f_{x11}$ = 400 mm). The SSI image can be used to reconstruct the electric field, including its amplitude and phase, relative to the reference beam. A flip mirror $M_6$ can change the signal beam incident onto either WGG or reference mirror $M_7$. After obtaining the two SSI images of the reference mirror and WGG, the spectral phase difference could reveal the WGG-induced optical dispersion. The reconstructed electric field is shown in Fig. 4(c), the blue curve is the amplitude and the magenta curve is the spectral phase. By fitting the spectral phase curve with Taylor polynomials, the WGG-induced GDD was determined to be around 5250 $fs^2$. A few thousand GDD would greatly broaden ultrashort laser pulses with a pulse width below 100 fs. Therefore, although using WGG for spatial filtering can reduce background noise, an ultrashort-pulse compressor would be required to compensate for optical dispersion to achieve efficient multiphoton excitation.

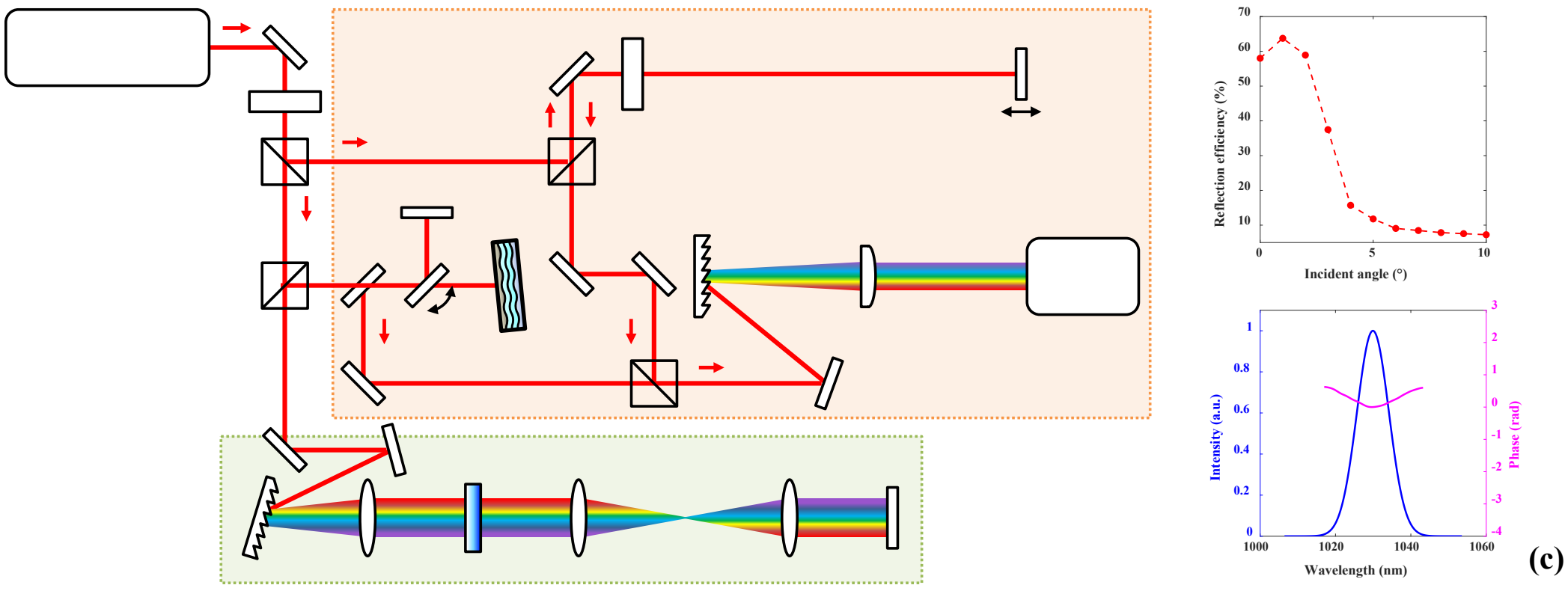

Fig. 4 (a) The reflection efficiency at different incident angles of the ultrafast laser at wavelength of 1030 nm. (b) Schematic of the SSI setup and an ultrashort pulse compressor. (c) The reconstructed electric field of the spectral phase response of WGG. The blue curve is the amplitude and the magenta curve is the spectral phase.

## *3.2. TPEFM image with background noise elimination by spatial filtering*

Fig. 5(a) shows the TPEFM image of H&E-stained rabbit skin tissue integrated with an SLM-based aberration compensator but without WGG. The intrinsic optical aberrations were compensated by SLM. The background stray light and the SLM-induced higher-order diffraction beam were present in the system. Although Fig. 5(a) could observe the structural distribution, the background noise greatly reduces the contrast. After the WGG was placed in the system, Fig. 5(b) shows the TPEFM image with spatial filtering. Note that the optical aberrations were both compensated in Figs. 5(a) and (b). The sebaceous glands around the follicles showed clearer structures. The wavy collagen fibers also showed higher contrast. The results showed that image quality improved significantly after WGG successfully reduced background noise. Figs. 5(c) and (d) show the intensity profiles along the white dotted line in Fig. 5(a). The structural signals of the specimen remain at around the same intensity, and the background noise is reduced by approximately 12%. To further demonstrate the spatial filtering performance, Fig. 5(e) shows the ghost image excited by the high-order diffraction beam of the SLM with a slow laser-scanning rate, while the main system beam was blocked. Note that the main system beam was the first-order diffraction beam of the SLM, providing the aberration compensation phase. After the spatial filtering by WGG, Fig. 5(f) shows that the ghost image was significantly reduced, leaving only an extremely low-intensity background. The threshold settings were the same for Figs. 5(e) and (f). Fig. 5(g) shows the box plots of Figs. 5(e) and (f). The median value is reduced by 63%, and the maximum value is 2 times lower.

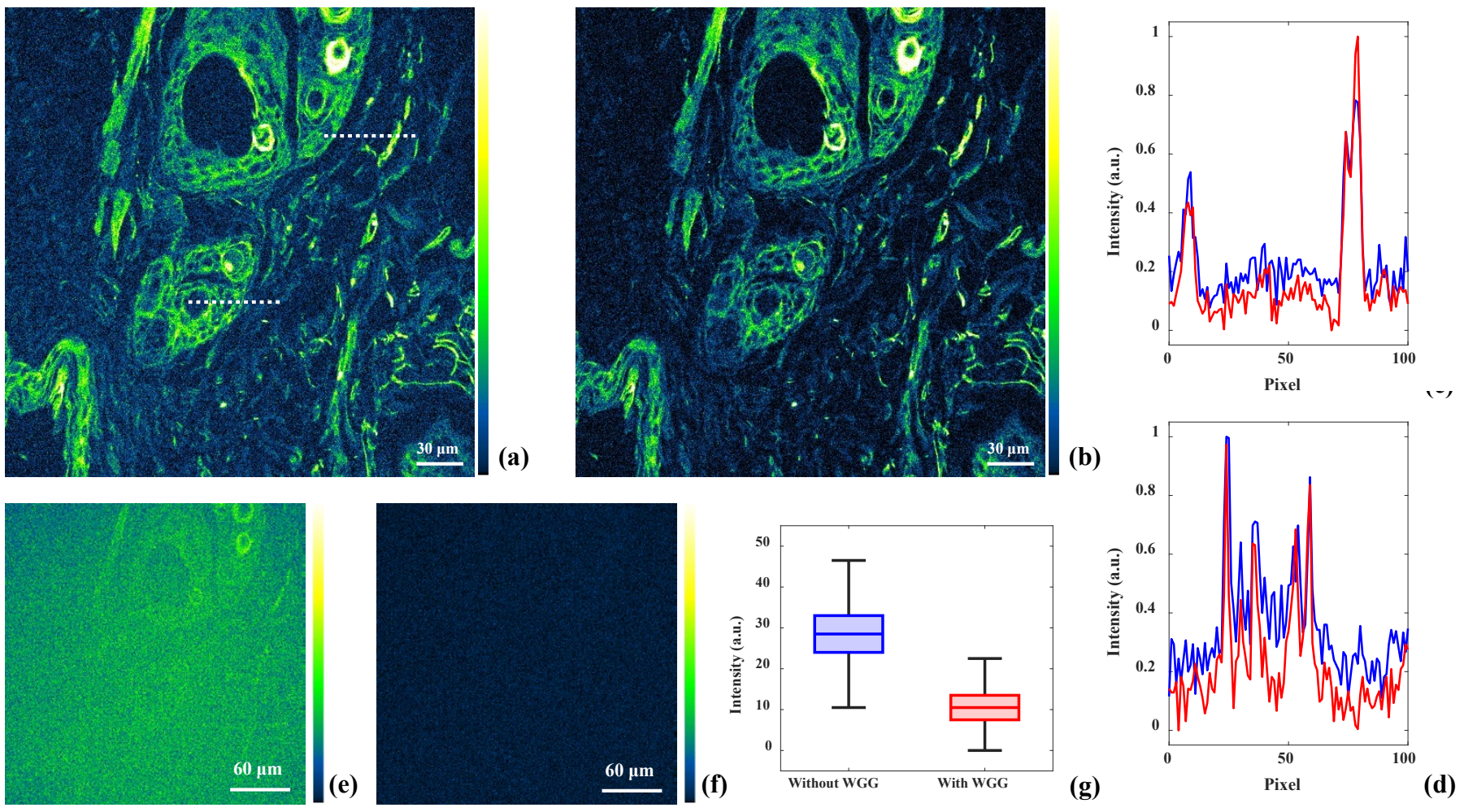

Fig. 5 The TPEFM images of H&E-stained rabbit skin with background stray lights (a) without and (b) with WGG. (c) and (d) The intensity profiles along the white dotted lines in (a). The blue and red curves show without and with WGG, respectively. The images of background noise excited by the 2-order diffraction beam of the SLM (e) without and (f) with WGG. (g) Box plot of (e) and (f). Note that (a) and (b) have the same threshold setting. (e) and (f) have the same threshold setting.

## 4. Conclusion and discussion

In this study, a photonics crystal based device, WGG, was introduced and integrated into the MPEFM system. A nanostructured thin film fabricated on the nano-modulated substrate was designed to introduce Fano-like resonances that were sensitive to laser wavelength and incident angle. The intrinsic optical properties enabled the WGG to perform spatial filtering of ultrafast lasers. Compared with a pinhole-based spatial filter, the WGG had much higher power resistance and simpler system integration without needing careful pinhole alignment. Furthermore, the optical dispersion of the WGG was successfully examined to study the influence on the quality of ultrashort laser pulses and MPEFM performance. The GDD is estimated to be around 5250 $fs^2$ by SSI and can be compensated by a liquid lens-based compressor. Finally, with the presence of background noise, such as stray light and SLM-induced higher-order diffraction beam, the WGG successfully suppressed the background by 12% and greatly improved the image contrast. In the presence of SLM-induced high-order diffraction beam alone, the median value was reduced by 63% and the ghost image was significantly reduced with WGG.

The current WGG achieved 65% power efficiency at a 1° incident angle at 1030 nm. However, power efficiency can be increased by improving fabrication quality to approach the simulated result of over 90%. Furthermore, the WGG is a 1D structure and the spatial filtering is performed for only one spatial-frequency axis. Although a 2D WGG design is theoretically possible, the fabrication is difficult to achieve a high-quality and uniform structure. Instead, a second 1D WGG can be placed by rotating it 90° and performing spatial filtering along the other perpendicular spatial-frequency axis. Therefore, using 2 WGGs placed orthogonally could achieve 2D spatial filtering that could eliminate a broader range of stray light. To achieve a narrower angular filtering bandwidth for higher-contrast background noise suppression, a nanostructured multilayer coating on nano-modulated substrates offers more degrees of freedom to improve the performance. On the other side, deep learning is a rapidly developing and powerful technique for optimizing the structural parameters of photonic crystal elements [42].

### Funding

We acknowledge the support from the National Science and Technology Council, Taiwan (115-2221-E-006-157-MY2, 115-2640-E-006-002, 114-2622-E-006-029, 113-2923-E-006-010-MY2, and 113-2221-E-006-108-MY3). L. G. and K. S. received funding from the Research Council of Lithuania (LMTLT), agreement No. S-LT-TW-24-9. K. S. was supported by Spanish Ministry of Science, Innovation and Universities (MICINN) under the project PID2022-138321NB-C21.

### Declaration of Competing Interest

The authors declare that they have no known competing financial interests or personal relationships that could have appeared to influence the work reported in this paper.

### Data availability

Data will be made available on request.